%% file: main.tex
\documentclass[10pt,twocolumn,letterpaper]{article}

\usepackage[pagenumbers]{cvpr} %

\input{preamble}

\definecolor{cvprblue}{rgb}{0.21,0.49,0.74}
\usepackage[pagebackref,breaklinks,colorlinks,allcolors=cvprblue]{hyperref}

\title{\method: Self-Supervised Image-Conditioned 4D Gaussian Splatting \\for Behavioral Tracking of Freely Moving Animals}

\author{Kyung Chul Lee\textsuperscript{1,*} \ Yuchen Wang\textsuperscript{1,*} \ Vu Trung Nghia Nguyen\textsuperscript{1} \ Roarke Horstmeyer\textsuperscript{2} \ Kevin C. Zhou\textsuperscript{1,\dag}\\
\textsuperscript{1}University of Michigan \quad \textsuperscript{2}Duke University\\
{\tt\small \{kcleebme, wangyuch, nvtnghia, kczhou\}@umich.edu}\\
{\tt\small roarke.w.horstmeyer@duke.edu}}

\begin{document}
\maketitle
{\renewcommand{\thefootnote}{*}\footnotetext{These authors contributed equally.}}
{\renewcommand{\thefootnote}{\dag}\footnotetext{Corresponding author.}}
\input{fig/teaser}
\input{sec/0_abstract}

\input{sec/1_intro}
\input{sec/2_related}

\input{sec/3_method}

\input{sec/4_experiments}

\input{sec/5_conclusion}

\newpage
{
    \small
    \bibliographystyle{ieeenat_fullname}
    \bibliography{kit_strings,main}
}

\clearpage

\end{document}

%% file: preamble.tex
\usepackage{cuted} %

\usepackage{currfile} %

\usepackage{caption} %

\usepackage{multirow}
\usepackage{amssymb}
\usepackage{pifont}
\usepackage{makecell}

\usepackage{xspace}
\newcommand{\method}{4DSplatTracker\xspace} %

%% file: fig/teaser.tex
\begin{strip}
\centering
\includegraphics[width=1.0\linewidth]{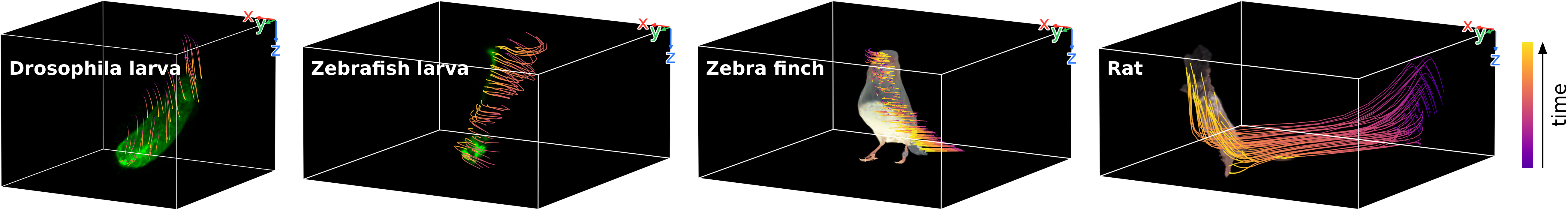}
\captionsetup{hypcap=false}

\captionof{figure}{\textbf{Joint 3D reconstruction and persistent dense tracking of a freely moving animal with \method}}
\captionsetup{hypcap=true}
\label{fig:\currfilebase}%
\end{strip}

%% file: sec/0_abstract.tex
\begin{abstract}
Detailed behavioral quantification of freely moving animals in experimental settings requires both full 3D shape reconstruction and motion tracking over long multi-view recordings. Feed-forward 3D Gaussian splatting (GS) methods do not explicitly enforce temporal correspondence, and deformation-based 4D GS suffer from drift across long recordings and high motion. We propose \method, a self-supervised feed-forward deformation-based approach that maps multi-view videos to 4D GS representations whose Gaussians remain semantically persistent across time. To achieve this, a canonical cloud of 3D Gaussians is deformed via control nodes, whose motion vectors are predicted by an MLP conditioned only on multi-view image evidence. The canonical cloud and MLP are optimized jointly via a rendering-based loss. Every Gaussian across time stays anchored to the canonical GS representation, thereby enabling generalizable dense tracking across long, potentially interrupted periods and large, rapid motions without drift. We evaluate \method on eight multi-view videos spanning five animal species (zebrafish, fruit fly, zebra finch, mouse, rat). \method achieves state-of-the-art image quality on held-out camera views and video frames at high speed, and recovers dense tracking without supervision or a separate step. We also release our 52-view fluorescence videos with pose tracking data as a new benchmark for 4D reconstruction and tracking of freely moving model organisms.

\end{abstract}

%% file: sec/1_intro.tex
\input{fig/pipeline}
\section{Introduction}
\label{sec:intro}

Animals exhibit wide ranges of complex behaviors whose detailed quantification and understanding are critical in neuroscience research. Researchers are increasingly developing synchronized multi-view video recording systems~\cite{bala2020openmonkeystudio,an2023mammal,dunn2021dannce,goffinet2025posesplatter,gunel2019deepfly3d,ispizua2026whole,chen2026zebrapheno3d,zhou2025reflect} to uncover and study complex animal behaviors across 4D spatial and temporal scales. Quantifying animal behavior from such recordings requires both detailed multi-view 3D shape reconstruction and persistent motion tracking that remains robust to high motion across long durations. However, methods built for animal behavior address these two tasks separately, and general 4D reconstruction methods that do both are not built for long specimen recordings with fast motion. Furthermore, many existing multi-view 3D reconstruction techniques such as neural radiance fields (NeRF)~\cite{mildenhall2021nerf} and Gaussian splatting (GS)~\cite{kerbl20233dgs} require slow iterative optimization and thus do not scale well to long 4D videos.  

\emph{Keypoint-based} learning methods~\cite{mathis2018deeplabcut,pereira2022sleap,dunn2021dannce} track a sparse set of anatomical landmarks, which typically require manual annotations for each species and rig. On the other hand, \emph{feed-forward Gaussian splatting} models built for laboratory animals, such as Pose Splatter~\cite{goffinet2025posesplatter} and
BEAST3D~\cite{wang2026beast3d}, can non-iteratively reconstruct an animal's complete 3D shape and appearance from multiple calibrated views in a single forward pass. However, they reconstruct each video frame independently without preserving Gaussian correspondence, thus requiring a separate tracking step. \emph{Deformable 4D Gaussian splatting}~\cite{yang2024deformable,wu20244dgs,huang2024scgs}, nominally addresses this correspondence issue by optimizing a canonical cloud of 3D Gaussians paired with a deformation field, so that every Gaussian maintains its identity across time. However, these time-conditioned methods target free-viewpoint replay of a captured sequence where every frame is already observed. The deformation only has to interpolate between fitted timestamps, and thus do not generalize well to unseen or high motion frames. Non-learning-based 4D GS methods that re-optimize the Gaussians frame-by-frame~\cite{luiten2024dynamic} also maintain identity, but accumulate drift over long recordings.

We propose \method, a self-supervised, feed-forward, image-conditioned 4D GS method that reconstructs the 3D shapes of freely moving organisms from multi-view video while simultaneously enabling dense, long-term, large motion-robust tracking. To achieve this, \method maintains single canonical 3D Gaussian representation, which is deformed via a dense set of control nodes to represent different video frames. A motion network predicts each node's deformation, conditioned only with multi-view images evidence rather than the timestamp so that the network can generalize to unseen frames. As such, \method can be trained on a small subset of a longer video and applied to the unseen frames. The canonical cloud and the motion network are trained jointly via a rendering loss-based self-supervision, without need for manual annotation per animal or recording rig. Because every node inherently represents the same animal feature at all time points, correspondence is inherently established, enabling dense, drift-free, manual labeling-free tracking over long (and even interrupted) recording periods.
Quantitative and qualitative experiments show robust 3D reconstruction and tracking on held-out cameras and video frames across five species from three recording rigs. Our contributions are summarized as follows:

\begin{itemize}
\item A self-supervised, feed-forward 4D GS framework that reconstructs dynamic 3D shape of freely moving animals, maintaining persistent pan-video Gaussian correspondence for dense tracking across long, potentially interrupted periods and large, rapid motions.
\item A canonical 3D GS representation, jointly updated with a light-weight motion network through training conditioned on multi-view image data (rather than timestamp) to enable generalization to unseen frames.
\item We release an expanded version of the dataset introduced by Zhou et al.~\cite{zhou2025reflect}, comprising five 52-view recordings of fluorescently labeled animals. This dataset includes 1) calibrated multi-view videos, 2) conventional voxel-based 4D reconstructions, and 3) registration-based 6D pose tracking data, providing a benchmark for 4D reconstruction and tracking of freely moving model organisms.
\end{itemize}

%% file: fig/pipeline.tex
\begin{figure*}[!ht]
\centering
\includegraphics[width=0.9\linewidth]{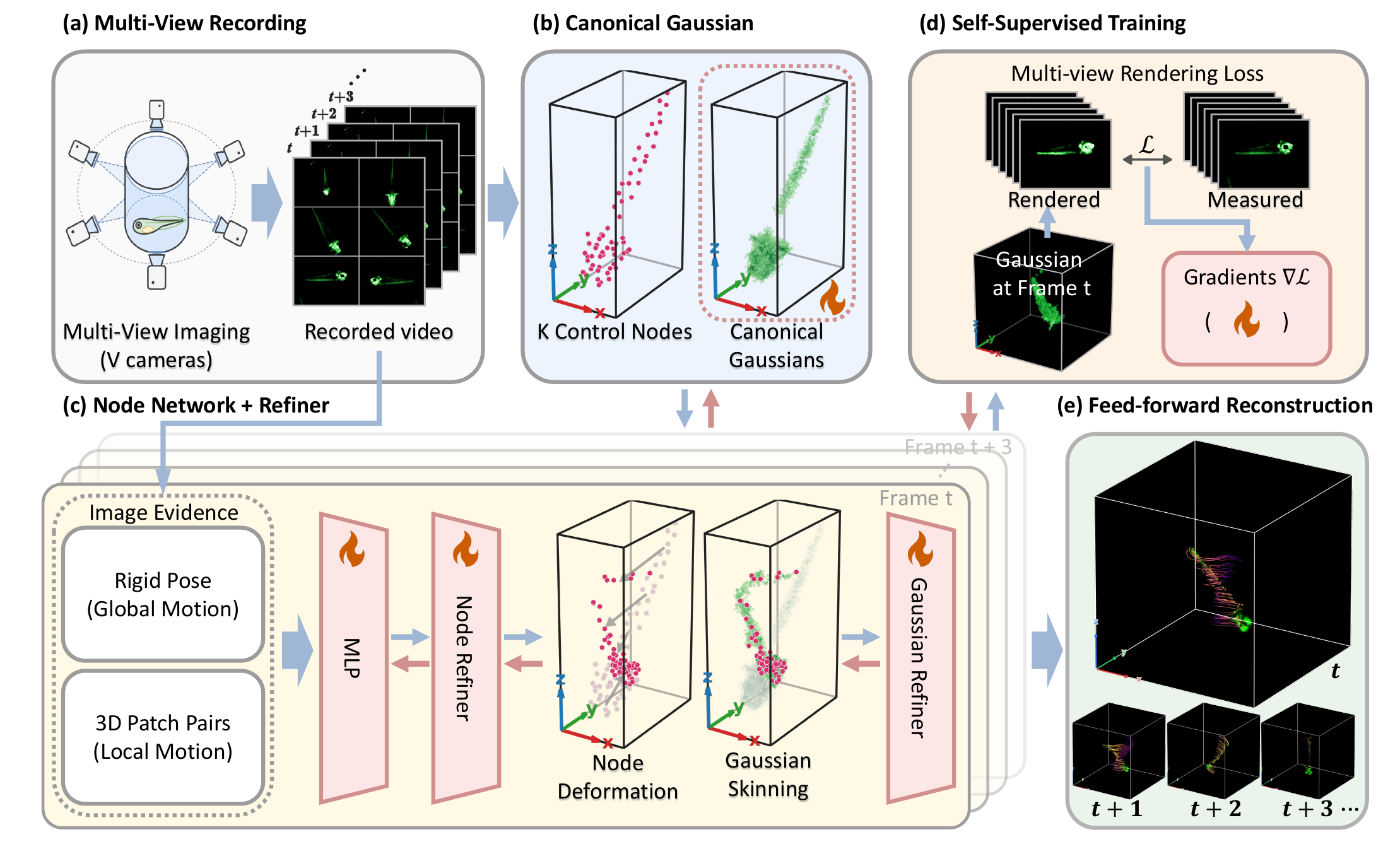}
\caption{\textbf{Overview of \method.}
\textbf{(a)} $V$ calibrated cameras record synchronized video of a freely moving animal.
\textbf{(b)} Canonical cloud of Gaussians shared for all frames is initialized with $t_0$ with $K$ control nodes.
\textbf{(c)} An MLP predicts node motion from a rigid pose and 3D patch pairs computed from the multi-view images at frame $t$. Two refiner networks then correct the nodes and Gaussians.
\textbf{(d)} The Gaussians posed at frame $t$ are rendered in every camera and compared with the multi-images to generate the self-supervised loss. Resulting gradients $\nabla \mathcal{L}$ optimize (b) and (c) jointly.
\textbf{(e)} Unseen frames are reconstructed from their respective multi-view images, and the Gaussians provide dense 3D tracks.
 }
\label{fig:pipeline}
\end{figure*}

%% file: sec/2_related.tex
\section{Related work}
\label{sec:relatd}

\textbf{3D animal pose and tracking.}
Many animal pose methods detect keypoints in each camera view with a network trained on labeled frames~\cite{mathis2018deeplabcut,pereira2022sleap} and triangulate them in 3D across calibrated cameras~\cite{nath2019dlc3d,karashchuk2021anipose,gunel2019deepfly3d,bala2020openmonkeystudio,ravan2023zebrafish,chen2026zebrapheno3d, ispizua2026whole}; DANNCE instead predicts points in a multi-view 3D volume~\cite{dunn2021dannce} and BKinD-3D discovers them without labels~\cite{sun2023bkind3d}. 
All of these follow a sparse set of landmarks and do not recover shape.

Surface methods recover the body from keypoints~\cite{an2023mammal,higami2024ratbodyformer} and, in single images and monocular videos, they reconstruct animals using shape templates and RGB-trained priors~\cite{zuffi2017smal,yang2022banmo,yang2023rac,wu2023magicpony,li2024fauna}. 
Recent 4D variants fit monocular videos with motion tied to the timestamp~\cite{dabhi2026rat4d,li2026progressive,liao2025pad3r,zhong2026animal4d}. These variants may assume quadruped models~\cite{li2024fauna} that do not generalize to other species~\cite{li2026progressive,zhong2026animal4d}, and none evaluates dense tracking.

Several point tracker methods avoid animal labels by learning from synthetic and real RGB videos~\cite{doersch2023tapir,karaev2024cotracker,karaev2025cotracker3}, but need per-pixel depth to track in 3D~\cite{xiao2025spatialtrackerv2,ngo2025delta,rajic2025mvtracker}.

\textbf{Dynamic Gaussians and deformation fields.} 3D GS~\cite{kerbl20233dgs} is a widely used approach for high-quality scene reconstructions, extended by many works to dynamic subjects. 
Deformation-field methods move each Gaussian with a network queried at each timestamp~\cite{yang2024deformable,wu20244dgs,bae2024ed3dgs}. SC-GS~\cite{huang2024scgs} moves the Gaussians via control nodes, using a network to predict each node's rigid motion based on queried positions and time points. Several later works extends node deformation ~\cite{wan2024skgs,yao2025riggs,zhang2025mbgs,chen2026tokens2nodes}. 
With motion tied to timestamps, these methods must memorize the all deformation across the video, demanding larger models to maintain quality as recordings grow longer.
They also refit for new frames and struggle with rapid specimen movements, and none evaluates dense tracking.
Avatar methods instead drive the Gaussians with each frame's body pose rather than time~\cite{li2024animatablegaussians,lei2024gart}, but need a fitted body template and a pose estimate for every frame. Monocular methods optimize each video against depth and 2D tracks from RGB-trained models~\cite{lei2025mosca,wang2025shapeofmotion,park2025splinegs,zhang2026se3bsplinegs,stearns2024marbles}; some report 3D tracking, but only on RGB video.

Frame-by-frame methods update one fixed set of Gaussians per frame, giving tracking~\cite{luiten2024dynamic}; variants add part-level motion, 2D tracks, and node graphs~\cite{deng2026pamosplat,yin2025trackersplat,jiang2024hifi4g,jiang2024dualgs}. Each frame may take seconds to minutes to optimize and accumulate error. Streaming variants also add Gaussians~\cite{sun20243dgstream,girish2024queen, nguyen2026quarcgs}, which could interfere with tracking. IGS predicts each frame's motion with a network, but relies on pretrained RGB optical flow and re-densifies the Gaussians at every key frame~\cite{yan2025igs}.

\textbf{Feed-forward 3D reconstruction.}
Popular feed-forward transformer-based reconstruction models predict cameras and 3D points from unposed images in one network pass~\cite{wang2024dust3r,wang2025vggt}. Later extensions handle streaming and dynamic video~\cite{wang2025cut3r,zhuo2025streamvggt,zhang2025monst3r, he2026dynamicvggt}, with some outputting 3D tracks~\cite{sucar2025dpm,feng2025st4rtrack,zhang2026d4rt}.
Splatting models predict Gaussians from a few posed views~\cite{charatan2024pixelsplat,chen2024mvsplat,zhang2024gslrm,zheng2024gpsgaussian} with 4D extensions~\cite{ren2024l4gm,liang2025btimer,lin2025dgslrm,lin2026movies,hu2026forge4d,zhang2025monst3r}.
These general-purpose models train on large RGB datasets often with dense 3D ground truth that lab recordings lack. These models (e.g., VGGT~\cite{wang2025vggt}, AnySplat~\cite{jiang2025anysplat}, E-RayZer~\cite{zhao2026erayzer}) fail to recover animal shape from few-view, wide-baseline laboratory recording rigs~\cite{goffinet2025posesplatter,wang2026beast3d}.

For lab animals, researchers have instead trained via self-supervision on each recording setup and predict Gaussians from a few calibrated views~\cite{goffinet2025posesplatter,wang2026beast3d}. MoReMouse reconstructs a mouse from a single image after training on renders of a mouse avatar~\cite{zhong2026moremouse}, and light-field networks reconstruct fluorescence volumes directly~\cite{wang2021vcdnet,lu2025serenet,he2025xlfmformer}.
Pose Splatter requires a separate tracking step~\cite{goffinet2025posesplatter}, and BEAST3D needs labeled keypoints to estimate pose~\cite{wang2026beast3d}. These methods do not give dense correspondence between frames. 
Training can also be costly: BEAST3D training requires $\sim$32 hours on eight A100 GPUs per dataset~\cite{wang2026beast3d}, and XLFM-Former use 1,300 A100 GPU-hours~\cite{he2025xlfmformer}. 
Our method is self-supervised, does not rely on pretrained models, and recovers dense, persistent 3D correspondence.
We predict node motion from each frame's images, generalizing to frames unseen with a compact model that trains efficiently on a single GPU.

%% file: sec/3_method.tex
\section{Method}
\label{sec:method}

\method takes a synchronized video from $V$ calibrated cameras and initializes a canonical cloud of 3D Gaussians, which a deformation field transforms into the 3D representation at each video frame (\cref{fig:pipeline}).
The deformation is anchored at $K$ control nodes, whose motion at frame $t$ is predicted by a network from the multi-view image evidence at that frame.
Two render-and-compare refiners then correct the nodes and the individual Gaussians.
Gaussians are rendered and compared with the measured multi-view images to compute a loss that is minimized with respect to the model and motion network, without keypoint annotations or 3D ground truth.
As the network is conditioned on the multi-view images, we can train on a small subset of video frames and perform fast and accurate inference on the remaining/future frames. The output inherently gives dense tracking across the entire video without feature drift.

\subsection{Preliminaries}
\label{sec:prelim}

\paragraph{Gaussian primitives.}
We represent the animal as a set of anisotropic 3D Gaussians~\cite{kerbl20233dgs}. 
Each Gaussian $i$ has a mean $\boldsymbol{\mu}_i\in\mathbb{R}^3$, a rotation quaternion $\mathbf{q}_i\in\mathbb{R}^4$, a scale $\mathbf{s}_i\in\mathbb{R}^3$, an opacity $o_i\in(0,1)$ and an appearance $c_i$. 
Its density is $G_i(\mathbf{x})=\exp\big(-\tfrac12(\mathbf{x}-\boldsymbol{\mu}_i)^\top\boldsymbol{\Sigma}_i^{-1}(\mathbf{x}-\boldsymbol{\mu}_i)\big)$ with covariance $\boldsymbol{\Sigma}_i=\mathbf{R}_i\mathbf{S}_i\mathbf{S}_i^\top\mathbf{R}_i^\top$, where $\mathbf{R}_i$
is the rotation matrix of $\mathbf{q}_i$ and $\mathbf{S}_i=\mathrm{diag}(\mathbf{s}_i)$. 
A pixel $\mathbf{u}$ composites the Gaussians from front to back,
\begin{equation}
I(\mathbf{u})=\sum_i c_i\alpha_i\prod_{j<i}(1-\alpha_j),\qquad \alpha_i=o_i\,G_i'(\mathbf{u}),
\label{eq:render}
\end{equation}
where $G_i'$ is Gaussian $i$ projected into the image~\cite{zwicker2001ewa}.
$c_i$ represents view-independent color: 3 channels for RGB videos and 1 channel for fluorescence videos.
Each pixel of the fluorescence system has its own calibrated ray~\cite{zhou2025reflect}. We trace these rays with 3DGRT~\cite{moenneloccoz2024_3dgrt}, which finds the Gaussians each ray hits through a bounding volume hierarchy on GPU ray-tracing hardware, and composites them in depth order via \cref{eq:render}.

\textbf{Control-node deformation.}
We adopt the control-node deformation of SC-GS~\cite{huang2024scgs}.
Among the $N$ Gaussians of the canonical representation, $K\ll N$ control nodes are placed at the centers of $K$ Gaussians chosen by farthest-point sampling. 
Nodes are not rendered; they only move the Gaussians.
Node $k$ has a canonical position $\mathbf{p}_k\in\mathbb{R}^3$ and a radius $\sigma_k$ that sets how far its influence reaches, and at frame $t$ a rotation matrix $\mathbf{R}_k(t)$ and a translation vector $\mathbf{T}_k(t)$.
Each Gaussian $i$, with canonical mean $\bar{\boldsymbol{\mu}}_i$, is transformed according to its nearest nodes $\mathcal{N}(i)$ in the canonical representation via linear blend skinning~\cite{sumner2007embedded},
\begin{equation}
\boldsymbol{\mu}_i(t)=\sum_{k\in\mathcal{N}(i)} w_{ik}\big(\mathbf{R}_k(t)(\bar{\boldsymbol{\mu}}_i-\mathbf{p}_k)+\mathbf{p}_k+\mathbf{T}_k(t)\big),
\label{eq:lbs}
\end{equation}
with weights~\cite{newcombe2015dynamicfusion,dou2016fusion4d} given by
\begin{equation}
w_{ik}=\frac{\hat{w}_{ik}}{\sum_{k'\in\mathcal{N}(i)}\hat{w}_{ik'}},
\hat{w}_{ik}=\exp\Big(-\frac{\|\bar{\boldsymbol{\mu}}_i-\mathbf{p}_k\|^2}{2\sigma_k^2}\Big).
\label{eq:weights}
\end{equation}
The Gaussian's rotation is blended from the node rotations with the same weights.
Unlike SC-GS, whose node transforms depend only on node position and time, ours depend on image evidence from frame $t$ (\cref{sec:node}). This lets our method follow motion in frames never seen during training.

\subsection{Canonical Gaussians}
\label{sec:canonical}

The animal is a set of $N$ Gaussians $\mathcal{G}=\{(\bar{\boldsymbol{\mu}_i},\mathbf{s}_i,\mathbf{q}_i,c_i,o_i)\}_{i=1}^N$. We initialize $N$ Gaussians at canonical frame $t_0$ by placing them in occupied voxels of $t_0$'s conventional
reconstruction volume~\cite{zhou2025reflect} (fluorescence) or mask-carved volume~\cite{goffinet2025posesplatter} (RGB). We also take appearance (and opacity for fluorescence) from the volume. These canonical Gaussians are then fitted to $t_0$ alone, and afterwards to all training frames (\cref{sec:forward}).

Our canonical Gaussians provide two important qualities: \textbf{(1)} We always keep $N$ fixed. Gaussians are never cloned, pruned or re-detected, so identity cannot change. \textbf{(2)} Gaussians are shared by all training frames. As such, Gaussians hidden in one frame may be fitted by frames where the specimen turns them into view. 

\subsection{Image-conditioned node motion}
\label{sec:node}

Time-conditioned deformation networks~\cite{pumarola2021dnerf,yang2024deformable,wu20244dgs,huang2024scgs,cao2024nstm} predict the motion of a canonical point $\mathbf{p}$ from the timestamp, $\Psi(\mathbf{p},t)$. Images are used only in the training loss, so a new frame is posed by interpolating the fitted motion from its timestamp.

We replace the timestamp with evidence read from frame $t$'s images, in two parts.
\textbf{(1)} A rigid pose $\mathcal{T}_t$ that captures how the whole animal moves and turns.
\textbf{(2)} Around each node $k$, 3D patch pairs $\mathcal{P}_k(t)$ that capture the local motion not in the rigid pose.
Both are read from back-projected volume $B_t$, coarse 3D maps of where the animal is, and are computed once before training.
A node network $f_\theta$ turns this evidence into the motion of each node.

\textbf{Back-projected volume and rigid pose.}
To compare each frame with the canonical frame in 3D, we turn frame $t$'s images into a volume $B_t$, without reconstruction or optimization.
Each 3D point $\mathbf{x}$ takes the average of the per-view measurements it projects to,
\begin{equation}
B_t(\mathbf{x})=\frac{1}{|\mathcal{V}(\mathbf{x})|}\sum_{v\in\mathcal{V}(\mathbf{x})} S^{t}_{v}\big(\pi_v(\mathbf{x})\big),
\label{eq:backproj}
\end{equation}
where $\mathcal{V}(\mathbf{x})$ are the cameras that see $\mathbf{x}$, $\pi_v$ is the calibrated projection into camera $v$, and $S^{t}_{v}$ is camera $v$'s image at frame $t$ for fluorescence, or its foreground mask for RGB, which makes $B_t$ a soft visual hull. The result is a blurred map of where the animal is, coarse but enough to locate it.

\textbf{Rigid pose.}
The rigid pose $\mathcal{T}_t(\mathbf{x})=\mathbf{R}(t)\,\mathbf{x}+\mathbf{b}(t)$ comprises a rotation matrix $\mathbf{R}(t)$ and translation vector $\mathbf{b}(t)$ and matches the canonical animal pose with that at frame $t$.
We calculate these parameters by maximizing the overlap of the two volumes, $B_t(\mathcal{T}_t(\mathbf{x}))\approx B_{t_0}(\mathbf{x})$.
Because every pose is aligned to the canonical frame, no frame-by-frame errors accumulate.

\textbf{3D patch pairs.}
The rigid pose misses how each part of the body deforms; to quantify this, we compare each node at the back-projected volume of frame $t$ with the node at back-projected volume of the canonical frame.
For node $k$ and each spacing $h$, we crop two $7\times7\times7$ patches, (1) from frame $t$'s $B_t(x)$ where the rigid pose puts the node, and (2)  from the canonical's $B_{t_0}$ at the node,
\begin{equation}
\begin{aligned}
P^{h}_{k,t}(\mathbf{o}) &= B_{t}\big(\mathcal{T}_t(\mathbf{p}_k+h\,\mathbf{o})\big),\\
P^{h}_{k,t_0}(\mathbf{o}) &= B_{t_0}\big(\mathbf{p}_k+h\,\mathbf{o}\big),
\end{aligned}
\label{eq:patches}
\end{equation}
with $\mathbf{o}\in\{-3,\dots,3\}^3$ as the offsets for the patch and $h\in\{18,6,2\}$ voxels.
Wide spacings in $h$ catch large motions, narrow ones small shifts. Together, the pairs at the spacings $(P^{h}_{k,t},P^{h}_{k,t_0})$ form $\mathcal{P}_k(t)$.

\textbf{Node network.}
A node network $f_\theta$ takes the patch pairs as inputs, each encoded by a small 3D CNN $E_\theta$, together with the rigid offset $\mathcal{T}_t(\mathbf{p}_k)-\mathbf{p}_k$ and the canonical position $\mathbf{p}_k$, and predicts the node's rotation and translation in \cref{eq:lbs},
\begin{multline}
\big(\mathbf{R}_k(t),\,\mathbf{T}_k(t)\big)\\
=f_\theta\Big(\{E_\theta(P^{h}_{k,t},P^{h}_{k,t_0})\}_{h},\;\mathcal{T}_t(\mathbf{p}_k)-\mathbf{p}_k,\;\mathbf{p}_k\Big).
\end{multline}
$E_\theta$ and $f_\theta$ are trained jointly with the rest of the model.

\subsection{Render-and-compare refinement}
\label{sec:refine}
Two refiners to correct the output of the node network's predictions against frame $t$'s images. 
Each refiner renders the current estimate and compares all frame $t$ images through a cost volume $\hat{\mathbf{C}}$.  

Like the patches, the cost volume is read on a grid of offsets $h\,\mathbf{o}$ (\cref{eq:patches}), at its own spacings. Unlike the patches, it compares a rendering with the measured image~\cite{teed2020raft}.
For node $k$ at its current position $\mathbf{x}_k$,
\begin{equation}
\hat{C}^{h}_k(\mathbf{o})=\frac{1}{|\mathcal{V}_k|}\sum_{v\in\mathcal{V}_k}\mathrm{sim}\big(\hat{\mathbf{d}}_v(\mathbf{x}_k),\,\mathbf{d}_v(\mathbf{x}_k+h\,\mathbf{o})\big),
\label{eq:refcost}
\end{equation}
where $\hat{\mathbf{d}}_v$ and $\mathbf{d}_v$ are learned features of the rendering and of the measured image at a point's projection into camera $v$, and $\mathcal{V}_k$ are the cameras that see the node.

\textbf{Node refiner.}
The node refiner ($r_\phi$) corrects each node's translation with the cost volume,
\begin{equation}
\mathbf{T}_k(t)\leftarrow\mathbf{T}_k(t)+r_\phi\big(\hat{\mathbf{C}}_k(t)\big),
\label{eq:refine}
\end{equation}
where $\hat{\mathbf{C}}_k(t)$ is centered at the node's current position and $r_\phi$ is a small MLP output. 

\textbf{Gaussian refiner.}
The nodes carry smooth motion at the scale of their spacing and cannot fix smaller errors, such as a thin tail a few voxels off. 
After the node refiner, we render again and build a cost volume $\hat{C}_i$ around each Gaussian $i$ over a smaller window, from which a network $g_\psi$ predicts a bounded correction,
\begin{equation}
(\Delta\boldsymbol{\mu}_i,\Delta\mathbf{s}_i,\Delta\mathbf{q}_i,\Delta\mathbf{c}_i)=g_\psi\big(\hat{\mathbf{C}}_i(t), \bar{\boldsymbol{\mu}}_i\big),
\label{eq:gauss}
\end{equation}
with $\bar{\boldsymbol{\mu}}_i$ the Gaussian's canonical mean.
Opacity is not changed, and a penalty keeps the corrections small (\cref{eq:loss}).

\subsection{Training}
\label{sec:forward}
The whole model is trained jointly on a subset of the recording's frames by minimizing
\begin{equation}
\mathcal{L}=\mathcal{L}_{\text{img}}+\lambda_{\text{track}}\mathcal{L}_{\text{track}}+\mathcal{L}_{\text{reg}}.
\label{eq:loss}
\end{equation}
$\mathcal{L}_{\text{img}}$ compares the renderings with the measured images. 
For fluorescence, it is a weighted mean-squared error (MSE) that down-weights bright pixels~\cite{zhou2025reflect}, to minimize false-positive structures in the background.
For RGB, it is an L1 color loss plus an intersection-over-union loss between the rendered opacity and the animal's mask~\cite{goffinet2025posesplatter}.
$\mathcal{L}_{\text{track}}$ pulls each node's predicted position $\mathbf{p}_k+\mathbf{T}_k(t)$ toward its rigidly moved position $\mathcal{T}_t(\mathbf{p}_k)$ with a Charbonnier penalty~\cite{charbonnier1994two}.
$\mathcal{L}_{\text{reg}}$ collects standard regularizers, such as an as-rigid-as-possible
term on the nodes~\cite{sorkine2007arap} and a penalty on the size of the Gaussian refiner's residuals; the full list is in the supplement.

%% file: sec/4_experiments.tex
\section{Experiments}
\label{sec:exp}

\subsection{Datasets}
\cref{tab:datasets} summarizes the diverse datasets used in our experiments, spanning five species and three multi-view recording rigs. The first comprises five 8-bit fluorescence recordings of freely moving zebrafish and \textit{Drosophila} (fruit fly) larvae, each captured by 52 synchronized and calibrated cameras at 30 or 120 fps. We expand and curate the dataset of Zhou et al.~\cite{zhou2025reflect} into a new benchmark for 4D reconstruction and tracking of freely moving animals, which we release with this paper. Specifically, we have \textbf{(1)} truncated the videos to only include periods where the animal remains trackable, \textbf{(2)} added accompanying conventional voxel-based 4D reconstructions, \textbf{(3)} provided rigid registration-based 6D pose tracking data, and \textbf{(4)} added a fifth video of a highly dynamic zebrafish larva.

We also evaluate on RGB recordings from two sources. Pose Splatter~\cite{goffinet2025posesplatter} provides a 30-minute recording of a freely moving mouse and a 20-minute recording of a zebra finch, each captured by six synchronized calibrated cameras. Rat7M~\cite{dunn2021dannce} provides recordings of a freely moving rat in a cylindrical arena from six camera angles, with motion capture of 20 body markers. All three are prepared with Pose Splatter's released preprocessing, which also removes the global pose.

\textbf{Held-out frames and views.}
For the fluorescence recordings, the training frames are semi-evenly spaced across the recording using non-integer strides and rounding to the nearest frame. The stride is 1.1 frames on zebrafish-heart (270/301) and \emph{Drosophila}-pericardial (156/174), 3.0 on zebrafish-notochord (240/710), 3.6 on zebrafish-neural (240/865) and 8.0 on \emph{Drosophila}-muscle (150/1{,}201). We score every 10th held-out video frame and four held-out views among the 52 cameras (11, 23, 28 and 41).

For the RGB recordings, we follow Pose Splatter's protocol, which split each video into thirds to construct the training/validation/test sets, and kept every 5th frame. We do not use the validation set (the middle third), so our evaluation occurs on frames several minutes after the last training frame. Camera 5 is also held out from training.

\begin{table}[t]
\caption{\textbf{Datasets.} We used 8 videos from 3 datasets, with varying numbers of camera views, video frames, and frame rates. Each video also has a tracking reference for validation. 
}
\centering
\footnotesize
\setlength{\tabcolsep}{1pt}
\begin{tabular*}{\columnwidth}{@{\extracolsep{\fill}}clcccl@{}}
\toprule
 & Dataset & Views & Frames & fps & Tracking reference \\
\midrule
\multirow{5}{*}{\rotatebox[origin=c]{90}{Fluorescence}} & Zebrafish-notochord & 52 & 710 & 120 & rigid registration \\
 & Zebrafish-heart & 52 & 301 & 30 & rigid registration \\
 & Zebrafish-neural & 52 & 865 & 120 & rigid registration \\
 & \emph{Drosophila}-muscle & 52 & 1{,}201 & 120 & rigid registration \\
 & \emph{Drosophila}-pericardial & 52 & 174 & 30 & rigid registration \\
\midrule
\multirow{3}{*}{\rotatebox[origin=c]{90}{RGB}} & Mouse~\cite{goffinet2025posesplatter} & 6 & 10{,}800 & 6 & 2D keypoints \\
 & Zebra finch~\cite{goffinet2025posesplatter} & 6 & 7{,}200 & 6 & 2D keypoints \\
 & Rat7M~\cite{dunn2021dannce} (s1-d1) & 6 & 25{,}200 & 24 & 3D motion capture \\
\bottomrule
\end{tabular*}
\label{tab:datasets}
\end{table}

\subsection{Evaluation}

\paragraph{Reconstruction quality.}
We measure reconstruction quality as the peak signal-to-noise ratio (PSNR) between rendered and measured images, averaged over the held-out views and video frames. For RGB videos, we also include silhouette IoU following Pose Splatter~\cite{goffinet2025posesplatter} evaluation.

Because the animal rests in many frames, an average over all unseen frames hides how well a model handles motion.
We therefore split the unseen frames of each recording at the animal's median speed, computed from its tracking reference (Tab.~\ref{tab:recon_avg}), into a low-motion and a high-motion half, and report both.

\textbf{Tracking.}
We compare each model's tracks with the tracking reference of each recording at specific tracked points. 
On fluorescence, the tracked points are chosen from the control nodes. 
On Rat7M, the tracked points are the 20 Rat7M motion-capture markers.
In the mouse and finch, the tracked points are the keypoints released with Pose Splatter.
Each is attached at one training frame shared by all trackers (the anchor) to its 8 nearest Gaussians, and follows them into every test frame.

\emph{Accuracy} (\cref{tab:tracking_val}) is the median 3D error over reference points and test frames. \emph{Drift} (\cref{fig:tracking}) is accuracy over time. \emph{Consistency} (\cref{fig:tracking}) is how much the tracked points varies with respect to reference value or ground truth over time.

\textbf{Runtime.}
We report training time and per-frame inference for each video, all on a single NVIDIA RTX PRO 4000 Blackwell (24 GB).

\textbf{Comparisons.}
We evaluate \method against a diverse range of techniques that differ in how they model the temporal relationship between video frames. Pose Splatter~\cite{goffinet2025posesplatter} and BEAST3D~\cite{wang2026beast3d}, both specifically designed for laboratory animals, are feed-forward GS methods that reconstruct each frame independently. Dynamic 3D Gaussians~\cite{luiten2024dynamic} updates each frame from the previous one, maintaining correspondence over time. SC-GS~\cite{huang2024scgs} shares our control-node representation but conditions on the timestamp, so it isolates the conditioning signal. For tracking we also compare against CoTracker3~\cite{karaev2025cotracker3}, a pretrained 2D point tracker whose tracks we triangulate to 3D, and we turn Pose Splatter into a tracker by registering its Gaussians across frames with Coherent Point Drift (CPD)~\cite{myronenko2010cpd}.

\begin{table}[t]
\caption{\textbf{Reconstruction quality}, averaged across the five fluorescence and across the three RGB recordings. PSNR is measured on held-out cameras at unseen frames, averaged over the low- and high-motion halves (and both) of each recording.}
\centering
\footnotesize
\setlength{\tabcolsep}{2.2pt}
\begin{tabular*}{\columnwidth}{@{\extracolsep{\fill}}l ccc ccc c@{}}
\toprule
 & \multicolumn{3}{c}{Fluor.\ PSNR (dB)$\uparrow$} & \multicolumn{3}{c}{RGB PSNR (dB)$\uparrow$} & RGB \\
\cmidrule(lr){2-4}\cmidrule(lr){5-7}
Method & low & high & low+high & low & high & low+high & IoU$\uparrow$ \\
\midrule
Dyn. 3D Gauss. & 30.91 & \textbf{30.54} & 30.72 & 28.08 & 27.38 & 27.73 & 0.733 \\
BEAST3D & 29.94 & 29.30 & 29.61 & 25.66 & 25.72 & 25.69 & 0.614 \\
Pose Splatter & 27.55 & 27.22 & 27.39 & 30.13 & 29.95 & 30.04 & \textbf{0.797} \\
SC-GS & 30.63 & 28.90 & 29.78 & 27.26 & 26.86 & 27.06 & 0.645 \\
\midrule
\method & \textbf{31.69} & 30.49 & \textbf{31.11} & \textbf{30.37} & \textbf{30.15} & \textbf{30.26} & 0.794 \\
\bottomrule
\end{tabular*}
\label{tab:recon_avg}
\end{table}

\input{fig/qualitative}

\input{fig/fluor_tracking}

\begin{table}[t]
\centering
\footnotesize
\caption{\textbf{Tracking accuracy} on unseen frames: median 3D error of the tracked points over all test frames. $^*$The level a tracker must beat: given by Pose Splatter's per-frame center and heading~\cite{goffinet2025posesplatter}. It roughly follows the animal's position and heading but not its deformation.}
\setlength{\tabcolsep}{0.5pt}
\begin{tabular*}{\columnwidth}{@{\extracolsep{\fill}}l ccc@{}}
\toprule
 & \makecell{Fluorescence} & \multicolumn{2}{c}{RGB} \\
\cmidrule(lr){2-2}\cmidrule(l){3-4}
Tracking & \makecell{3D err.$\downarrow$\\($\mu$m)} & \makecell{3D err.$\downarrow$\\(mm)} & \makecell{3D err.$\downarrow$ (mm)\\ drift (Q1 $\to$ Q4)} \\
\midrule
Global pose only$^\ast$ & -- & 16.3 & 17.6 $\to$ 16.4 \\
Dynamic 3D Gauss.~\cite{luiten2024dynamic} & 507 & 242.2 & 65.2 $\to$ 363.3 \\
CoTracker3~\cite{karaev2025cotracker3} & 98 & 61.1 &  48.9 $\to$ 51.9 \\
Pose Splatter~\cite{goffinet2025posesplatter} + CPD~\cite{myronenko2010cpd} & 105 & 14.1 & 16.7 $\to$ 13.2 \\
SC-GS~\cite{huang2024scgs} & 361 & 17.5 & 18.7 $\to$ 17.5 \\
\midrule
\method & \textbf{90} & \textbf{8.7} & \textbf{9.9 $\to$ 8.7} \\
\bottomrule
\end{tabular*}
\label{tab:tracking_val}
\end{table}

\subsection{Results}
\paragraph{\method achieves high 3D reconstruction quality.}
\cref{fig:qual} shows example reconstructions and \cref{tab:recon_avg} summarizes the image metrics on each dataset, averaged across unseen test frames in both the low- and high-motion groups. \method achieves the highest average fidelity overall on both fluorescence and RGB videos. As \method estimates the canonical shape using information from the whole recording, body parts occluded in one frame can be observed in other frames when the animal is in a different pose to improve the reconstruction quality. Pose Splatter~\cite{goffinet2025posesplatter} and BEAST3D~\cite{wang2026beast3d}, however, estimate the entire shape from multi-view data for each frame separately and thus can't leverage cross-frame information. We also note that SC-GS~\cite{huang2024scgs}, which conditions on timestamp, has difficulty generalizing to unseen timestamps, even when interpolating between trained timestamps for the fluorescence videos. 

\textbf{\method simultaneously achieves accurate, drift-free tracking.}
As \method deforms the same canonical set of Gaussians into the 3D representation at every video frame, inter-frame correspondence is automatically established to enable tracking without supervision or a separate step. 
\cref{fig:tracking} shows representative tracking comparisons across several methods, including example trajectories of animal body parts (a-b), and drift and shape consistency across time (c-d). \method has the lowest tracking error across all datasets on unseen frames, with minimal drift -- its error does not grow across the extrapolated frames (\cref{tab:tracking_val}). Furthermore, it has the highest Rat7M shape consistency (\cref{fig:tracking}d), closely matching the ground truth inter-marker separation. Since Dynamic 3D Gaussians~\cite{luiten2024dynamic} sequentially reconstructs each video frame, it accumulates error over time, leading to drift (\cref{fig:tracking}c; \cref{tab:tracking_val}). SC-GS~\cite{huang2024scgs} is not expected to extrapolate beyond its training temporal range, and thus its tracking error reflects the baseline pose compensation.
Pose Splatter~\cite{goffinet2025posesplatter} does not enforce inter-frame correspondence and thus uses CPD~\cite{myronenko2010cpd} in a separate tracking step. While Pose Splatter matches \method on image quality, its tracking accuracy and shape consistency are lower. CoTracker3~\cite{karaev2025cotracker3} almost matches tracking accuracy \method on fluorescence videos, but not on the RGB videos.

\textbf{Optimization cost.}
We measure cost on zebrafish-notochord (fluorescence) and Rat7M (RGB) recordings. \method trains one model per recording, which takes about 2 hours on a single GPU. Thereafter, each frame is non-iteratively reconstructed in about 1\,s in a single network inference step. Since our method is not causal, multiple video frames can be batched and processed in parallel in any order. Dynamic 3D Gaussians~\cite{luiten2024dynamic}, in contrast, optimizes every frame, so its cost grows with recording length and exceeds ours after 650 frames. Pose Splatter~\cite{goffinet2025posesplatter} and BEAST3D~\cite{wang2026beast3d} avoid per-recording training, but require long training periods (8\,h) and their reconstruction quality drops on new recordings and animal species.

\subsection{Ablations}
\begin{table}[t]
\centering
\footnotesize
\caption{\textbf{Ablations.} One component is ablated from \method per row. Resulting PSNR (in dB) is reported for the low- and high-motion halves (and both) of each recording, as well as the median 3D tracking error on the high-motion half (in $\mu$m for fluorescence, mm for RGB) on unseen frames.}
\setlength{\tabcolsep}{2.4pt}
\begin{tabular*}{\columnwidth}{@{\extracolsep{\fill}}cl ccc c@{}}
\toprule
 & & \multicolumn{3}{c}{PSNR (dB)$\uparrow$} & Tracking$\downarrow$ \\
\cmidrule(lr){3-5}
 & Variant & low & high & low+high & high \\
\midrule
\multirow{7}{*}{\rotatebox[origin=c]{90}{\makecell{Zebrafish-\\notochord}}} & \method & 33.66 & \textbf{31.55} & \textbf{32.62} & \textbf{90} \\
\cmidrule(l){2-6}
 & no image conditioning & 33.07 & 29.38 & 31.26 & 211 \\
 & no control nodes & 31.23 & 28.79 & 30.03 & 560 \\
\cmidrule(l){2-6}
 & no 3D patch pair evidence & 33.41 & 30.33 & 31.89 & 117 \\
 & no rigid pose evidence & \textbf{33.83} & 31.01 & 32.44 & 158 \\
\cmidrule(l){2-6}
 & no Gaussian refiner & 33.04 & 30.41 & 31.75 & 126 \\
 & no node and Gaussian refiner & 32.86 & 30.43 & 31.66 & 106 \\
\midrule
\multirow{7}{*}{\rotatebox[origin=c]{90}{Rat7M}} & \method & 25.97 & \textbf{25.86} & \textbf{25.92} & \textbf{16.8} \\
\cmidrule(l){2-6}
 & no image conditioning & 22.77 & 22.37 & 22.57 & 29.5 \\
 & no control nodes & 22.59 & 22.31 & 22.45 & 50.0 \\
\cmidrule(l){2-6}
 & no 3D patch pair evidence & 25.94 & 25.77 & 25.86 & 17.3 \\
 & no rigid pose evidence & \textbf{26.02} & 25.78 & 25.90 & 19.5 \\
\cmidrule(l){2-6}
 & no Gaussian refiner & 25.70 & 25.57 & 25.64 & 17.7 \\
 & no node and Gaussian refiner & 24.47 & 24.66 & 24.57 & 19.1 \\
\bottomrule
\end{tabular*}
\label{tab:ablation}
\end{table}

\paragraph{Conditioning signal.}
Each row of \cref{tab:ablation} ablates one component of \method (\cref{sec:node,sec:refine}). Image conditioning is the most important feature of our method. Conditioning on the timestamp instead, as in SC-GS, costs 2.2\,dB on the fast zebrafish-notochord frames and 3.4\,dB on Rat7M, raises the marker error on the fast frames from 16.8 to 29.5\,mm, and doubles the keypoint error on the mouse video. Giving every Gaussian its own motion as a function of time, as in Gaussian-Flow~\cite{lin2024gaussianflow}, rather than using control nodes also reduces accuracy. 

\textbf{Rigid pose and 3D patch pair evidence.}
The image conditioning evidence has two parts -- the rigid pose of the animal in frame $t$, which poses the body, and local 3D patches around each node. Rigid pose evidence matters the more for high motion, with the tracking error  rising from 90 to 158\,$\mu$m in zebrafish-notochord, and the marker error from 16.8 to 19.5\,mm in Rat7M after ablation. Without patch pair evidence, zebrafish-notochord loses 1.2\,dB on the fast frames and 0.25\,dB on the slow frames, and the tracking error rises to 117\,$\mu$m. Only with both pieces of evidence do we get the highest image and tracking accuracy on both zebrafish-notochord and Rat7M.

\textbf{Render-and-compare refinement.}
On zebrafish-notochord, removing the Gaussian refiner costs 0.9\,dB, as it fixes errors smaller than the node spacing. Removing the node refiner incurs an additional penalty. On Rat7M the node refiner matters more, and removing both costs 1.4\,dB and raises the marker error on the fast frames from 16.8 to 19.1\,mm. %

%% file: fig/qualitative.tex
\begin{figure}[t]
\centering
\includegraphics[width=\linewidth]{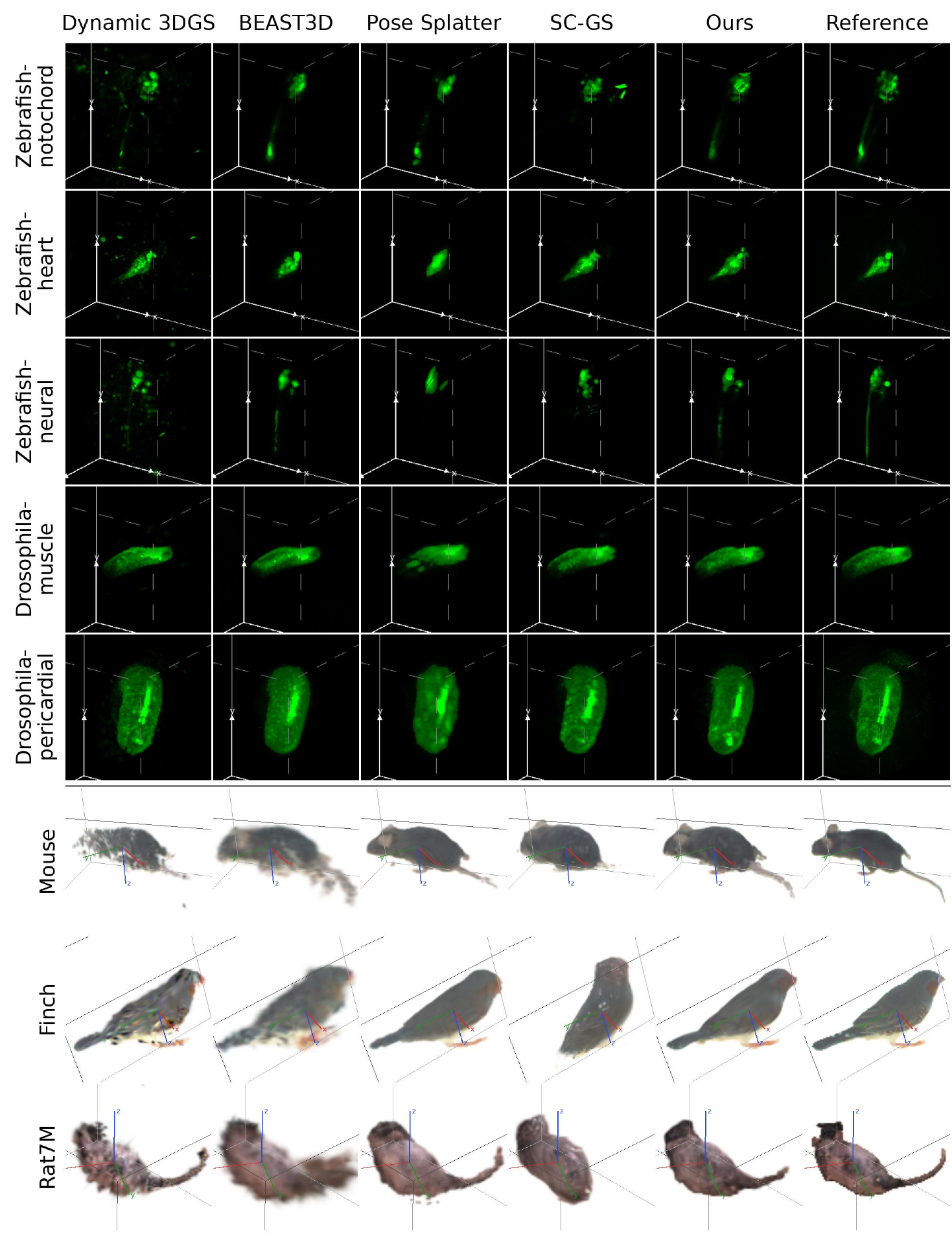}
\caption{\textbf{Reconstructions on unseen frames with high animal motion}. The fluorescence images show maximum-intensity projections of the animal 3D reconstructions in interpolated, held-out frames. The RGB images are rendered views of the 3D reconstruction from held-out frames.}
\label{fig:qual}
\end{figure}

%% file: fig/fluor_tracking.tex
\begin{figure*}[t]
\centering
\includegraphics[width=0.9\linewidth]{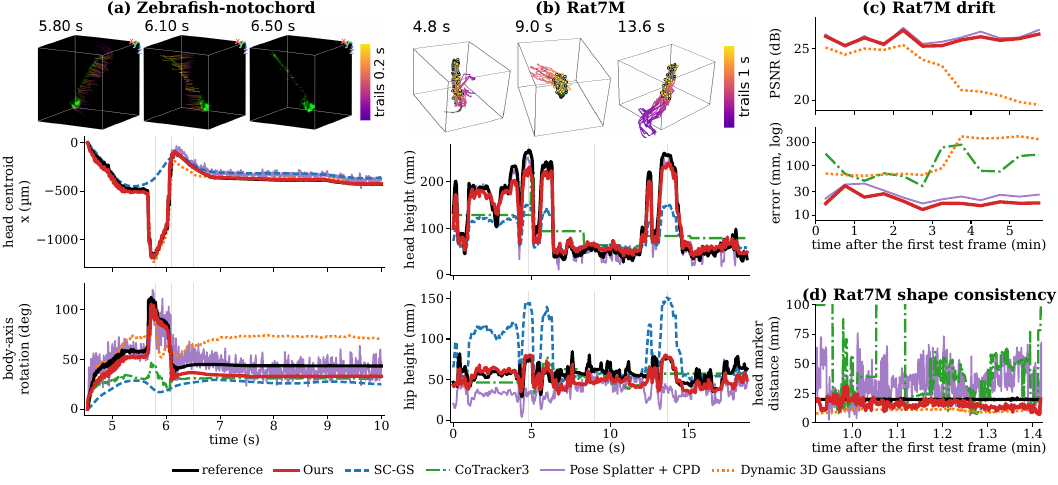}
\caption{\textbf{Tracking comparison on unseen frames.} (a) Zebrafish-notochord: example 3D Gaussian appearance with motion tracks (top), comparison of two components of the 6D pose across multiple methods (bottom), including the head pose registration reference (black). (b) Rat7M: example 3D Gaussian appearance and markers in the held-out camera (top), comparison of tracking at two marker positions (bottom), with motion capture ground truth (black). Dynamic 3D Gaussians falls outside the plot range. (c) Rat7M drift comparison, based on held-out PSNR (top) and median marker error (bottom) over the test frames. (d) Rat7M shape consistency comparison, based on the distance between the front and back head markers, which should be constant on the rigid skull, with motion capture ground truth in black.}
\label{fig:tracking}
\end{figure*}

%% file: sec/5_conclusion.tex
\section{Discussion and conclusion}
\label{sec:conclusion}
\method is a feed-forward, self-supervised GS model that jointly reconstructs the 3D shape of a freely moving animal and performs dense, persistent tracking, robust across long, potentially interrupted durations and large animal motion. Conditioning the motion network on multi-view image evidence rather than on time lets the model to generalize to unseen frames. Since \method maintains a single canonical 3D GS representation that is deformed to all frames, every Gaussian represents the same animal feature, so that correspondence is automatically established without keypoint labels or templates. We showed that \method achieves high reconstruction and tracking accuracy across a diverse range of multi-view videos, spanning eight recordings, three different recording rigs, two different contrast mechanisms, and five different animal species, moreover using the same model architecture with different renderers.  

\textbf{Limitations.} Although \method requires fitting one model per video, this cost is incurred once and amortizes over long recordings. Our method is also non-causal, so it cannot run on a live video streams. However, by the same token, non-causality allows us to process all frames in parallel in any order. The conditioning image evidence uses fixed, precomputed descriptors that may not generalize to all animal motion beyond those in the videos we tested. Training the encoder may alleviate this concern. A larger corpus of model organism multi-view recordings would improve the generalizability of the deformation model across a more diverse range of species, camera intrinsics and extrinsics, contrast mechanisms, and imaging modalities.